\documentclass[11pt]{article}
\usepackage[T1]{fontenc}
\usepackage{lmodern}
\usepackage[utf8]{inputenc}
\usepackage[margin=1in]{geometry}
\usepackage{amsmath,amssymb,graphicx,booktabs,url,listings}
\usepackage[authoryear,round]{natbib}
\usepackage[colorlinks=true,allcolors=blue]{hyperref}
\title{Intraclass correlation coefficients for binary and ordinal data: absolute agreement and consistency versions}
\author{
  Andrew Trigg\thanks{Clinical Statistics and Analytics, Bayer plc, Reading, UK. \href{mailto:andrew.trigg@bayer.com}{andrew.trigg@bayer.com}}
  \and
  Madhurima Majumder\thanks{Clinical Statistics and Analytics, Bayer HealthCare LLC, New Jersey, USA}
  \and
  Bohdana Ratitch\thanks{Clinical Statistics and Analytics, Bayer Inc., Mississauga, Canada}
  }

\date{\today}

\begin{document}
\maketitle
\begin{abstract}
Reliability of continuous measurements is often assessed using the intraclass correlation coefficient (ICC). Variants include the original ICC(1), absolute agreement ICC(A,1), and consistency ICC(C,1). Previously described binary and ordinal ICCs are analogous to ICC(1); corresponding versions of ICC(A,1) and ICC(C,1) have not been established. We propose categorical ICC(A,1) and ICC(C,1) using the latent-response formulation of a generalized linear mixed model with logit link. Simulations evaluated bias and coverage, varying the number of categories (2, 3, 5), sample size (50, 100, 250), number of raters (2, 5, 10), and between-subject variance (2, 3, 4). Bias decreased as the number of raters and number of categories increased. Bias was acceptable for ordinal measurements, or in the binary case with more than two raters; however, binary measurements assessed by only two raters showed underestimation. Coverage of confidence intervals was often below nominal levels, especially with two raters. We illustrate the approach with two worked examples assessing the inter-rater reliability of cervical carcinoma classifications and wine-tasting ratings. The proposed categorical ICC statistics can be used to estimate reliability according to absolute agreement or consistency definitions; however, caution is required for binary outcomes with only two raters.
\end{abstract}
\clearpage

\section{Introduction}
The intraclass correlation coefficient (ICC) is widely used across diverse fields such as medicine, education, psychology and genetics to summarise the correlation between multiple observations nested within units \citep{liljequist2019,mccraw1996}. The ICC is commonly applied as a reliability coefficient; for example, the test--retest reliability of a personality questionnaire, or the inter-rater reliability of a physical function test \citep{kottner2011}.

Generally, the ICC represents the following ratio:
\begin{equation}
\mathrm{ICC}
=
\frac{\text{variance of interest}}{\text{total variance}}
=
\frac{\text{variance of interest}}
{\text{variance of interest} + \text{unwanted variance}}
\end{equation}

reflecting a definition of reliability as the proportion of variance in a measurement attributable to true variance in the construct being measured. Unwanted variance will include error but can include other systematic biases.

There are three versions of the ICC for continuous data where each observation is a single measurement (rather than an average of multiple measurements). ICC(1) is derived from the following linear model:
\begin{equation}
y_{ij}=\mu+r_i+v_{ij}
\label{eq:oneway}
\end{equation}
where $y_{ij}$ is an observed value for subject $i$ by rater $j$, $\mu$ is a grand mean, $r_i\sim N(0,\sigma_r^2)$ is a random effect for subject $i$, and $v_{ij}\sim N(0,\sigma_v^2)$ represents error. The use of the term `rater' follows tradition, but this could also refer to different occasions or measurement methods. 

From this model, ICC(1) is defined as follows based on the estimated variance terms:
\begin{equation}
\operatorname{ICC}(1)=\frac{\sigma_r^2}{\sigma_r^2+\sigma_v^2}
\label{eq:icc1}
\end{equation}

Another version of the ICC, ICC(A,1), is a coefficient of absolute agreement in presence of measurement bias. This type of ICC is relevant when an absolute agreement between measurements is desired. It can be defined based on the following model, referred to as the two-way random effects model:
\begin{equation}
Y_{ij}=\mu+r_i+c_j+v_{ij}
\label{eq:twoway}
\end{equation}
where $c_j\sim N(0,\sigma_v^2)$ is a random effect for measurement $j$ (intra-subject variability) and all other terms are as previously defined. Based on this model, the population ICC is
\begin{equation}
\operatorname{ICC}(A,1)=\frac{\sigma_r^2}{\sigma_r^2+\sigma_c^2+\sigma_v^2}
\label{eq:icca}
\end{equation}

Lastly, ICC(C,1) is a coefficient of consistency in the presence of measurement bias. It is relevant when measurement bias, represented above by $c_j$, is present but considered acceptable because the measurement method produces a consistent ranking order of individuals, and the focus is on between-subject differences. Under the two-way random effects model in \eqref{eq:twoway},
\begin{equation}
\operatorname{ICC}(C,1)=\frac{\sigma_r^2}{\sigma_r^2+\sigma_v^2}
\label{eq:iccc}
\end{equation}
All three types of ICC can be estimated from variance components in the random-effects model. An alternate two-way mixed-effects model also produces estimates of ICC(A,1) and ICC(C,1), but there is no practical difference \citep{liljequist2019}; we therefore focus on the two-way random-effects model.
\subsection{ICCs for binary and ordinal data}
The approaches above are for continuous measures. This section describes existing methods for binary or ordinal measures. 

One approach to derive ICCs for binary or ordinal measurements is through fitting a generalized linear mixed model (GLMM) with a random effect for subject. Binary variables can be modelled using a logit link function as follows:
\begin{equation}
\begin{aligned}
\log\left(\frac{p_{ij}}{1-p_{ij}}\right)
&= \beta_0 + b_i \\
Y_{ij} \mid p_{ij}
&\sim \operatorname{Bernoulli}(p_{ij})
\end{aligned}
\label{eq:binaryglmm}
\end{equation}

where $p$ denotes the probability of being in the ‘High’ category, $\beta_0$ denotes a fixed intercept, and $b_i$ denotes a random effect varying between subjects (i.e., a random intercept $b_i\sim N(0,\sigma_b^2)$). Additional fixed effects for (possibly time-varying) covariates can be added to the above. The actual observed binary response $Y$ follows a Bernoulli distribution given $p$.

The model can alternatively be formulated \citep{rabehesketh2008, muthen1984} in terms of an underlying continuous response $Y^*_{ij}$, that is categorized using a threshold, e.g. $\tau_1$:
\begin{equation}
Y_{ij} =
\begin{cases}
0 & \text{if } Y^*_{ij} \leq \tau_1, \\
1 & \text{if } \tau_1 < Y^*_{ij}
\end{cases}
\end{equation}

A useful property of this formulation is that a linear model can be specified:
\begin{equation}
\begin{aligned}
Y^*_{ij}= \beta_0 + b_i + \epsilon_{ij} \\
\epsilon_{ij} \sim Logistic(0,1)
\end{aligned}
\label{eq:latenty}
\end{equation}

As the error is distributed according to the standard logistic function, its variance is not estimated from data but fixed at $\pi^2/3$ \citep{rabehesketh2008,goldstein2002}. Therefore, an ICC can be calculated based on the variance of the $b_i$ parameter in a logit model (e.g. \eqref{eq:binaryglmm}) as follows:
\begin{equation}
\text{Binary ICC(1)}=\frac{\sigma_b^2}{\sigma_b^2+\frac{\pi^2}{3}}
\label{eq:binaryicc}
\end{equation}
This is similar in nature to the continuous ICC(1) in \eqref{eq:icc1}.

The above methods for binary data can be extended to ordinal data by introducing multiple threshold parameters to the underlying continuous response formulation. Taking a 3-category ordinal variable as an example, there will be two thresholds:
\begin{equation}
Y_{ij} =
\begin{cases}
0 & \text{if } Y^*_{ij} \leq \tau_1, \\
\leq1 & \text{if } \tau_1 < Y^*_{ij} \leq \tau_2, \\
\leq2 & \text{if } \tau_2 < Y^*_{ij}
\end{cases}
\end{equation}

As with the binary case, a linear model is specified with $Y^*$ as the outcome. The ordinal ICC(1) is defined in the same way as the binary case as per \eqref{eq:binaryicc}.

This approach can be modified for GLMMs with a probit link function, where error variance is fixed at 1 \citep{rabehesketh2008,goldstein2002}. In this case, the ICC becomes:
\begin{equation}
\frac{\sigma_b^2}{\sigma_b^2+1}    
\end{equation}

The above approach is only appropriate if a clinical measure is indeed defined based on a categorisation of an underlying (possibly latent) continuous measurement; otherwise, other methods are available such as model linearization or simulation \citep{goldstein2002}. However, despite the underlying continuous measurement, the binary ICC is estimated by fitting a GLMM (with logit or probit link) to the binary response. 
The binary and ordinal ICC above is similar in nature to the continuous ICC(1), in the sense that no systematic error is assumed to exist. The use of GLMMs to estimate such ICCs has been described previously  \citep{rabehesketh2008,goldstein2002,nakagawa2017}. To the best of our knowledge, there are no published binary or ordinal ICCs corresponding to the ICC(A,1) and ICC(C,1). 

\subsection{Objectives}
The aim of this study is to develop ICCs suitable for binary and ordinal data that correspond to the ICC(A,1) and ICC(C,1), given to our knowledge these have not yet been described in the literature. The performance of these statistics is evaluated through simulations. Two worked examples are then presented.

\section{Methods}
\subsection{Binary ICC(A,1) and ICC(C,1)}
The underlying model to estimate binary ICC(A,1) and ICC(C,1) is similar in spirit to the two-way random effects model in the continuous case \eqref{eq:twoway}; where the binary response is modelled using a logistic GLMM. Using the underlying continuous response formulation of the logistic GLMM described above, the following model is specified:
\begin{equation}
\begin{aligned}
Y^*_{ij}=t+b_i+k_j+\epsilon_{ij} \\
\epsilon_{ij} \sim \operatorname{Logistic}(0,1)
\end{aligned}
\label{eq:categoricalmodel}
\end{equation}
Here, $t$ is a fixed intercept; $b_i\sim N(0,\sigma^2_b)$ is a random effect (offset in intercept) for subject $i$ (inter-subject variability); and $k_j\sim N(0,\sigma^2_k)$ is a random effect (offset in intercept) for measurement $j$ (intra-subject variability). Based on this model, the ICCs incorporating systematic error are as follows:
\begin{equation}
\text{Binary ICC(A,1)}=\frac{\sigma_b^2}{\sigma_b^2+\sigma_k^2+\frac{\pi^2}{3}}
\label{eq:caticca}
\end{equation}
\begin{equation}
\text{Binary ICC(C,1)}=\frac{\sigma_b^2}{\sigma_b^2+\frac{\pi^2}{3}}
\label{eq:caticcc}
\end{equation}

\subsection{Ordinal ICC(A,1) and ICC(C,1)}
The above methods for binary data can be extended to ordinal data by introducing multiple threshold parameters to the underlying continuous response formulation, as described above. The ordinal ICC(A,1) and ICC(C,1) are as defined as \eqref{eq:caticca} and \eqref{eq:caticcc} for the binary case. We use the term categorical ICC to refer to both the binary and ordinal versions.

\subsection{Confidence interval calculation}
Confidence intervals for the categorical ICC(1) and ICC(C,1) can be calculated simply by inserting the upper and lower bounds for $\sigma_b^2$ into the ICC formulae (i.e. \eqref{eq:binaryicc} and \eqref{eq:caticcc}). These bounds are commonly calculated using the profile likelihood method \citep{bates2015}.

Confidence interval calculation for the categorical ICC(A,1) is more complex given two random effects feature in the calculation ($\sigma_b^2$ and $\sigma_k^2$). Therefore, a delta approximation of the variance is used \citep{raykov2004}. In the case of two variables subject to a given function $g$, the delta method can be expressed as:
\begin{align}
\operatorname{Var}\{g(\sigma_b^2,\sigma_k^2)\}
&\approx \left(\frac{\partial g}{\partial \sigma_b^2}\right)^2\operatorname{Var}(\sigma_b^2)
 + \left(\frac{\partial g}{\partial \sigma_k^2}\right)^2\operatorname{Var}(\sigma_k^2) \notag\\
&\quad +2\left(\frac{\partial g}{\partial \sigma_b^2}\right)\left(\frac{\partial g}{\partial \sigma_k^2}\right)\operatorname{Cov}(\sigma_b^2,\sigma_k^2)
\label{eq:delta}
\end{align}
where
\begin{align}
\frac{\partial g}{\partial \sigma_b^2}
 &= \frac{\sigma_k^2+\frac{\pi^2}{3}}{\left(\sigma_b^2+\sigma_k^2+\frac{\pi^2}{3}\right)^2}
\label{eq:delta-db}\\
\frac{\partial g}{\partial \sigma_k^2}
 &= \frac{-\sigma_b^2}{\left(\sigma_b^2+\sigma_k^2+\frac{\pi^2}{3}\right)^2}
\label{eq:delta-dk}
\end{align}

The subject and rater random effects are considered independent, so that
\begin{equation}
\operatorname{Cov}(\sigma_b^2,\sigma_k^2)=0
\label{eq:delta-covariance}
\end{equation}
Consequently, the variance approximation simplifies to
\begin{equation}
\operatorname{Var}\{g(\sigma_b^2,\sigma_k^2)\}
\approx \left(\frac{\partial g}{\partial \sigma_b^2}\right)^2\operatorname{Var}(\sigma_b^2)
+\left(\frac{\partial g}{\partial \sigma_k^2}\right)^2\operatorname{Var}(\sigma_k^2)
\label{eq:delta-simplified}
\end{equation}

For example, after fitting the logistic GLMM in \eqref{eq:categoricalmodel}, suppose that estimated variance $\sigma_b^2=5$ with standard error 1.5, and estimated variance $\sigma_k^2=3$ with standard error 0.5. The variance of categorical ICC(A,1) is then approximated through the delta method by:
\begin{align}
\operatorname{Var}\{\text{Binary ICC}(A,1)\}
&\approx \left\{\frac{3+\frac{\pi^2}{3}}{\left(5+3+\frac{\pi^2}{3}\right)^2}\right\}^2(1.5)^2
 + \left\{\frac{-5}{\left(5+3+\frac{\pi^2}{3}\right)^2}\right\}^2(0.5)^2 \notag\\
&=0.007
\label{eq:delta-example}
\end{align}
The square root of this variance provides the standard error, which is then multiplied by a critical value (e.g. 1.96 for 95\%, or 1.645 for 90\%) and added or subtracted to the point estimate of ICC(A,1) to get upper or lower confidence limits respectively.

An alternative method to derive confidence intervals was applied based on a Fisher $z$ transformation of the ICC coefficients as described by \citet{mccraw1996}. First, a z-transformation is applied to the ICC coefficient as follows:
\begin{equation}
z=0.5\log\left\{\frac{1+(k-1)\operatorname{ICC}}{1-\operatorname{ICC}}\right\}
\label{eq:fisherz}
\end{equation}
Here, $k$ is the number of repeated measurements made for each subject. Next, the variance of $z$ is calculated as:
\begin{equation}
\operatorname{Var}(z)=\frac{k}{2(n-2)(k-1)}
\label{eq:fisherz-var}
\end{equation}
where  $n$ is the number of subjects. The square root of this variance \eqref{eq:fisherz-var} provides the standard error, which is multiplied by a critical value and added or subtracted to $z$ to get upper or lower confidence limits respectively. The final step is to convert the upper and lower limits for $z$ back to the original ICC scale using the inverse of the z-transformation:
\begin{equation}
\frac{\exp(2z)-1}{\exp(2z)+k-1}
\label{eq:fisherz-inverse}
\end{equation}

\subsection{Simulations to assess bias of binary versus underlying continuous ICCs}
Continuous data corresponding to the two-way random-effects model in \eqref{eq:twoway} were simulated for every combination of sample size (50, 100, and 250), number of raters (2, 5, and 10), and between-subject variance (2, 3, and 4), yielding 27 combinations. The intra-subject variance $\sigma_c^2$ was fixed at 2 and the error variance $\sigma_v^2$ at 1. 
Changing the between-subject variance $\sigma_r^2$ leads to different magnitudes of the continuous ICC as follows: 
\begin{itemize}
    \item $\sigma_r^2$ of 2, ICC(A,1) = 0.40 and ICC(C,1) = ICC(1) = 0.67
    \item $\sigma_r^2$ of 3, ICC(A,1) = 0.50 and ICC(C,1) = ICC(1) = 0.75
    \item $\sigma_r^2$ of 4, ICC(A,1) = 0.57 and ICC(C,1) = ICC(1) = 0.80
\end{itemize}

For each simulated dataset, the continuous ICC(A,1) and ICC(C,1) was calculated. Subsequently, the continuous variable was separately categorised into binary, 3-category and 5-category variables based on equal percentiles. The categorical ICC(A,1) and ICC(C,1) was calculated on the categorised data. All GLMMs were fitted with maximum likelihood based on Laplace approximation, using PROC GLIMMIX in SAS. 

The difference between categorical and continuous versions was summarised over 200 simulations for each of the 27 scenarios. This difference was calculated as categorical ICC minus continuous ICC, so negative values indicate the categorical version underestimates the continuous. The number of simulations per scenario was set at 200, assuming variance of the bias = 0.02 (based on earlier simulation work) and a requirement that the Monte Carlo standard error of the bias be $<0.01$ ($nsim = 0.02/0.01^2 = 200$) \citep{morris2019}. The 95\% CIs were compared to the true simulated values of the underlying continuous ICC, as listed above. 
For comparison, the ICC(1) was also assessed, based on simulating data from a one-way random effects model (\eqref{eq:oneway}).

Simulations were performed in SAS, with code provided in the Appendix.

\section{Simulation results}
\subsection{Convergence and singular fit}
All models converged when $N=100$ or $N=250$. For $N=50$, all models converged except when  the number of raters was 2 (convergence rates in these scenarios were $\geq98.5\%$). In scenarios when the number of raters was 2, some models displayed a singular fit, where the variance of the rater random effect was set to zero. This was especially prevalent in the binary case, where the percentage of models with singular fit ranged from 7.0\% to 18.5\% across scenarios (this ranged from 4.0\% to 11.5\% for 3-category and 3.5\% to 12.5\% for 5-category cases). Singular fits were not observed when the number of raters was 5 or 10, or when the model only included one random subject effect. Subsequent results exclude cases of non-convergence or singular fit.

\subsection{Bias}
Table~\ref{tab:bias} shows the mean bias for each scenario. Bias decreased with increasing number of raters and when moving from binary to ordinal outcome, whereas sample size and magnitude of between-subject variance did not have notable effects. In scenarios where the number of raters was 5 or 10, bias was low; however, with just 2 raters a large degree of underestimation was observed. In the binary and 3-category cases, bias was lower for the ICC(A,1) than the ICC(C,1) or ICC(1). This may be related to the former including two variance estimates (subject and rater) in the ICC calculation, where they offset each other; however, we were not able to arrive at any conclusive reasoning.

\begin{table}[p]
\centering
\caption{Mean bias of categorical ICCs across 200 simulations for each condition. Negative values indicate underestimation.}\label{tab:bias}
\scriptsize
\begin{tabular}{rrr|rrr|rrr|rrr}
\toprule
$N$ & Raters & $\sigma_u^2$ & \multicolumn{3}{c|}{ICC(1)} & \multicolumn{3}{c|}{ICC(A,1)} & \multicolumn{3}{c}{ICC(C,1)}\\
 & & & 2 cat & 3 cat & 5 cat & 2 cat & 3 cat & 5 cat & 2 cat & 3 cat & 5 cat\\
\midrule
50&2&2&\textbf{-.17}&-.09&-.05&-.09&.01&.03&\textbf{-.23}&-.07&-.05\\
50&2&3&\textbf{-.16}&-.08&-.05&\textbf{-.10}&.03&.03&\textbf{-.22}&-.05&-.04\\
50&2&4&\textbf{-.13}&-.07&-.03&\textbf{-.10}&.07&.05&\textbf{-.23}&-.01&-.02\\
50&5&2&-.06&-.04&-.03&-.01&.01&.01&-.05&-.02&-.02\\
50&5&3&-.06&-.03&-.03&-.01&.01&.02&-.05&-.02&-.02\\
50&5&4&-.06&-.04&-.02&-.01&.01&.01&-.04&-.02&-.01\\
50&10&2&-.04&-.03&-.03&.00&.00&.00&-.02&-.02&-.02\\
50&10&3&-.03&-.03&-.02&.00&.00&.00&-.02&-.01&-.02\\
50&10&4&-.04&-.03&-.02&-.01&.00&.00&-.02&-.01&-.01\\
100&2&2&\textbf{-.16}&-.08&-.05&\textbf{-.10}&.01&.03&\textbf{-.22}&-.07&-.04\\
100&2&3&\textbf{-.14}&-.07&-.04&-.09&.03&.04&\textbf{-.20}&-.04&-.03\\
100&2&4&\textbf{-.13}&-.06&-.03&\textbf{-.10}&.05&.04&\textbf{-.21}&-.02&-.03\\
100&5&2&-.06&-.04&-.03&-.01&.02&.02&-.06&-.02&-.02\\
100&5&3&-.05&-.03&-.02&.00&.01&.02&-.04&-.02&-.01\\
100&5&4&-.05&-.03&-.02&-.01&.01&.02&-.04&-.02&-.01\\
100&10&2&-.04&-.03&-.03&.00&.01&.00&-.03&-.02&-.02\\
100&10&3&-.03&-.02&-.02&.00&.00&.01&-.02&-.01&-.01\\
100&10&4&-.04&-.02&-.02&.00&.01&.01&-.02&-.01&-.01\\
250&2&2&\textbf{-.14}&-.08&-.04&\textbf{-.10}&.01&.03&\textbf{-.23}&-.07&-.04\\
250&2&3&\textbf{-.13}&-.07&-.03&-.09&.04&.04&\textbf{-.22}&-.03&-.03\\
250&2&4&\textbf{-.12}&-.06&-.03&-.09&.05&.04&\textbf{-.20}&-.02&-.02\\
250&5&2&-.06&-.04&-.03&.00&.01&.02&-.04&-.02&-.02\\
250&5&3&-.05&-.03&-.02&.00&.02&.02&-.04&-.01&-.01\\
250&5&4&-.05&-.03&-.02&-.01&.01&.02&-.04&-.01&-.01\\
250&10&2&-.03&-.03&-.03&.00&.01&.01&-.03&-.01&-.02\\
250&10&3&-.03&-.02&-.02&.00&.01&.01&-.02&-.01&-.01\\
250&10&4&-.03&-.02&-.02&.00&.01&.01&-.02&-.01&-.01\\
\bottomrule
\end{tabular}
\par\smallskip
\begin{minipage}{\linewidth}
\footnotesize
Values with absolute bias $\geq 0.1$ are in bold.
\end{minipage}
\end{table}

\subsection{Coverage}
\begin{figure}[t]
\centering
\includegraphics[width=\textwidth]{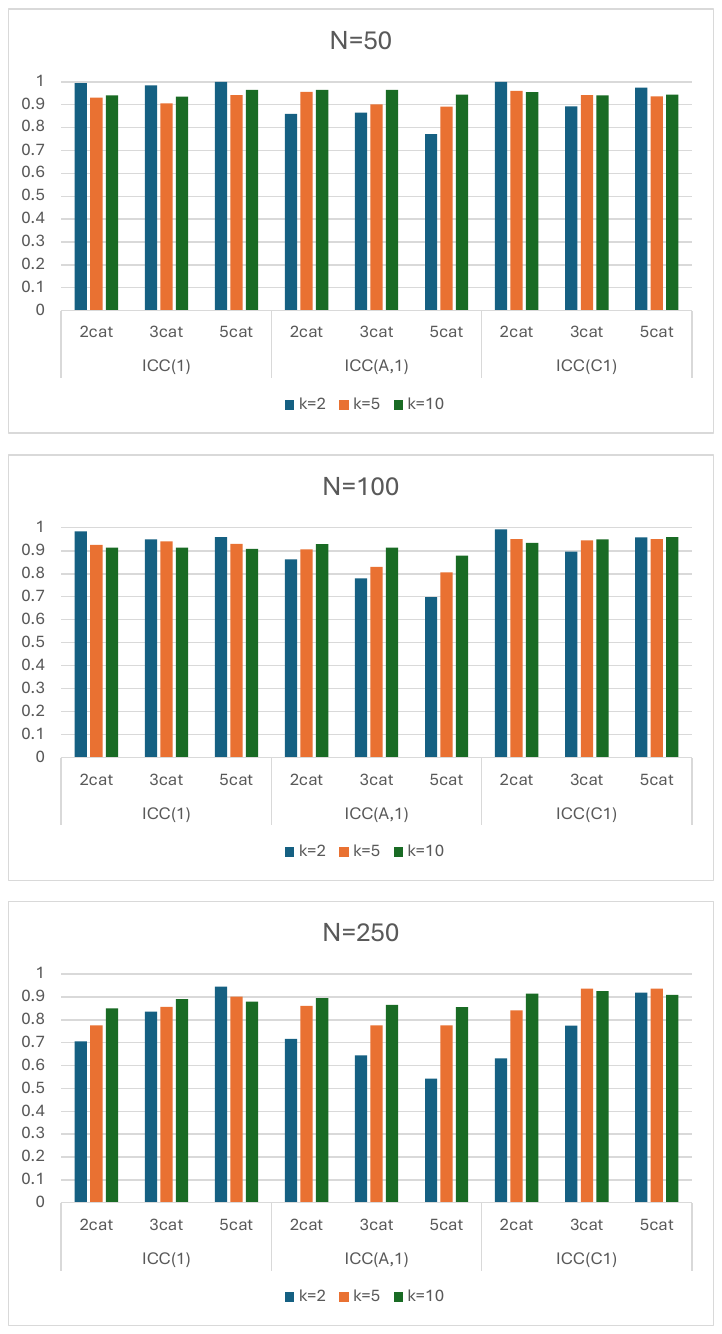}
\caption{Coverage of 95\% confidence intervals for each categorical ICC across conditions (between-subject variance fixed at 3). Ideally coverage of a 95\% CI should be close to 95\%, but this is frequently not the case. Performance is especially poor in scenarios with just 2 raters.}
\label{fig:coverage}
\end{figure}

Figure~\ref{fig:coverage} shows the coverage percentages across a range of scenarios when the between-subject variance is fixed at 3 (given this factor did not have any notable effect). Ideally coverage of a 95\% CI should be close to 95\%, but this is frequently not the case. Performance is especially poor in scenarios with just 2 raters. Coverage reduced with increasing sample size, mainly due to narrower CI widths around biased ICC estimates, thus failing to include the target value. Confidence intervals derived using a Fisher $z$ transformation showed worse coverage (data not shown).

\clearpage

\clearpage

\section{Worked examples}
\subsection{Cervical carcinoma}
A study by \citet{holmquist1967} aimed to understand variability in the classification of carcinoma through presenting 118 biopsies of the uterine cervix to seven pathologists. Each pathologist provided the following classification in increasing severity: 1 = ‘Negative’, 2 = ‘Atypical squamous hyperplasia’, 3 = ‘Carcinoma in situ’, 4 = ‘Squamous carcinoma’, and 5 = ‘Invasive carcinoma’. The inter-rater reliability as estimated by ordinal ICC(1), ICC(A,1) and ICC(C,1) is displayed in Table~\ref{tab:examples}, indicating moderate to good reliability \citep{koo2016}. Additionally, we dichotomised the ordinal classifications into 0 = ‘Negative’ and 1 = ‘Any other finding’; the binary ICCs were slightly higher than the ordinal counterparts (Table 2). This finding contrasts with the simulations where the binary ICCs tended to be lower than their ordinal counterparts

\subsection{Wine ratings}
An experiment was conducted on factors influencing the bitterness of white wines, described by \citet{randall1989} and available in the ordinal R package \citep{christensen2018}. Two bottles of wine were altered in terms of temperature (cold versus warm) and contact between juice and skins during wine production (yes or no), resulting in 2x2x2=8 unique wines. Each of the 8 wines are tasted by 9 different judges and rated in terms of bitterness (1 to 5 with higher categories indicating greater bitterness). The resulting ordinal ICCs in Table~\ref{tab:examples} indicate poor inter-rater reliability, although we acknowledge the small sample size. 

\begin{table}[h]
\centering
\caption{Categorical ICC estimates in worked examples.}\label{tab:examples}
\scriptsize
\begin{tabular}{lccc}
\toprule
Dataset & ICC(1), estimate (95\% CI) & ICC(A,1), estimate (95\% CI) & ICC(C,1), estimate (95\% CI)\\
\midrule
Cervical carcinoma (ordinal) & 0.711 (0.644, 0.780) & 0.726 (0.618, 0.835) & 0.814 (0.762, 0.863)\\
Cervical carcinoma (binary) & 0.719 (0.625, 0.815) & 0.762 (0.635, 0.888) & 0.844 (0.772, 0.908)\\
Wine ratings & 0.339 (0.160, 0.788) & 0.379 (0.066, 0.692) & 0.455 (0.242, 0.843)\\
\bottomrule
\end{tabular}
\par\smallskip
\begin{minipage}{\linewidth}
\footnotesize
Confidence intervals for ICC(1) and ICC(C,1) are based on profile-likelihood confidence limits for between-subject variance. Confidence intervals for ICC(A,1) use the delta method.
\end{minipage}
\end{table}

\section{Discussion}
In this study we present, test and apply ICC coefficients designed for binary or ordinal data, that reflect the three main variants of ICC for continuous data that handle systematic errors in different ways. We refer to these as the categorical ICC(1), ICC(A,1) and ICC(C,1).

The ICC estimates for ordinal data (3 or 5 categories) exhibited low bias across all conditions, even in sample sizes of 50. Therefore, we encourage researchers to evaluate reliability for ordinal measures using the approach in this paper, even in small studies.

Bias was especially high for cases with just two raters and a binary outcome, so caution is advised if faced with a similar scenario. In such cases it would be wise to additionally explore simpler summaries of agreement such as a cross-classification table (i.e. observed binary outcomes for one rater as rows and the other rater as columns) to help understand extent to which both measurements provide similar values. If possible, when validating binary outcomes, additional raters (or measurement occasions) should be included in the study to reduce the expected bias of estimates.

Coverage was often poor, with many confidence intervals failing to contain the true ICC value. Therefore, further research is warranted in this area, beyond confidence intervals calculated through the methods in this paper (profile likelihood and delta method).

Kappa statistics have previously been recommended to assess reliability of categorical measures \citep{kottner2011}. Additionally, some kappa coefficients for ordinal data have been shown to align with the continuous ICC(A,1) \citep{fleiss1973,vanbelle2024}.  However, this equivalence is based on calculating a continuous ICC(A,1) when treating the ordinal data as if it were continuous, rather than modelling the ordinal response. In our approach we model the ordinal data through an appropriate distribution and link function.

In conclusion, we present additional ICC statistics for categorical data that can estimate reliability under more flexible assumptions than what has previously been available.

\bibliographystyle{abbrvnat}
\bibliography{reference}

\section{Acknowledgments and funding}
The authors are grateful for feedback and discussion of an earlier version of this work during its presentation at the RSS Conference in 2023. All authors are salaried employees of Bayer; however, this work received no specific funding.

\section{SAS code to perform simulations}\label{sec11}
\begin{lstlisting}[language=SAS]

%let NumSamples = 200; /* number of samples */
%let vartime = 2;
%let varerror = 1;

/* 1. Simulate data */
data simdat;
call streaminit(17);
do N = 50, 100, 250;
    do times = 2, 5, 10;
        do varid = 2, 3, 4;
            do SampleID = 1 to &NumSamples;
                do subject = 1 to N;
                    intid = rand("normal",0,sqrt(varid));
                    *inttime = rand("normal",0,sqrt(&vartime));
                   * output;
                        do time = 1 to times;
                        error = rand("normal",0,sqrt(&varerror));
                        output;
                        end;
                END;
            end;
        end;
    end;
end;
run;

data simdat2;
call streaminit(1992);
do N = 50, 100, 250;
    do times = 2, 5, 10;
        do varid = 2, 3, 4;
        do SampleID = 1 to &NumSamples;
            do time= 1 to times;
                inttime = rand("normal",0,sqrt(&vartime));
                output;
            END;
            end;
            end;
        end;
    end;
run;

proc sort data=simdat; by N times varid sampleID time; run;
data simdat3;
    merge simdat simdat2;
    by N times varid sampleID time;
RUN;

proc sort data=simdat3; by N times varid sampleID subject time; run;

data simdat4;
    set simdat3;
    score = 1 + intid + inttime + error;
    score1 = 1 + intid + error;
RUN;

proc rank data=simdat4 out=simdat5 groups=2;
    by N times varid sampleID;
var score;
ranks score2cat;
run;

proc rank data=simdat5 out=simdat6 groups=2;
    by N times varid sampleID;
var score1;
ranks score12cat;
run;

proc rank data=simdat6 out=simdat7 groups=3;
    by N times varid sampleID;
var score;
ranks score3cat;
run;

proc rank data=simdat7 out=simdat8 groups=3;
    by N times varid sampleID;
var score1;
ranks score13cat;
run;

proc rank data=simdat8 out=simdat9 groups=5;
    by N times varid sampleID;
var score;
ranks score5cat;
run;

proc rank data=simdat9 out=simdat10 groups=5;
    by N times varid sampleID;
var score1;
ranks score15cat;
run;

ods listing close;

* ICC1 for continuous;
proc mixed data=simdat10 method=REML ;
    by n times varid sampleid;
    class subject;
    model score1 = ;
    random subject;
    ods output CovParms=cov1;
RUN;

proc transpose data=cov1 out=cov1w;
    by  n times varid sampleid;
    id covparm;
    var estimate;
RUN;

data icc1cont;
    set cov1w;
    icc1cont = subject / (subject + residual);
RUN;


* ICC2 and 3 for continuous;
proc mixed data=simdat10 method=REML ;
    by n times varid sampleid;
    class subject time;
    model score = ;
    random subject time;
    ods output CovParms=cov2;
RUN;

proc transpose data=cov2 out=cov2w;
    by  n times varid sampleid;
    id covparm;
    var estimate;
RUN;

data icc2cont;
    set cov2w;
    icc2cont = subject / (subject + time + residual);
    icc3cont = subject / (subject + residual);
RUN;

* ICC1 categorical - 2 categories;
proc glimmix data=simdat10 method=laplace ;
    by n times varid sampleid;
    class subject;
    model score12cat = / dist=binary;
    random subject;
    covtest / cl;
    ods output CovParms=cov12cat;
RUN;

data icc12cat;
    set cov12cat;
    icc12cat = estimate / (estimate + (constant("pi")**2)/3);
    icc12catlower = lowerwaldcl / (lowerwaldcl + (constant("pi")**2)/3);
    icc12catupper = upperwaldcl / (upperwaldcl + (constant("pi")**2)/3);
RUN;

* ICC 2 and 3 categorical - 2 categories;
proc glimmix data=simdat10 method=laplace ;
    by n times varid sampleid;
    class subject time;
    model score2cat = / dist=binary;
    random subject time;
    covtest / cl;
    ods output CovParms=cov22cat;
RUN;

proc transpose data=cov22cat out=cov22catw(drop=_NAME_);
    by  n times varid sampleid;
    id covparm;
    var estimate;
RUN;

proc transpose data=cov22cat out=cov22catw1(drop=_NAME_) prefix=stderr_;
    by  n times varid sampleid;
    id covparm;
    var stderr;
RUN;

proc transpose data=cov22cat out=cov22catw2(drop=_NAME_) prefix=lcl_;
    by  n times varid sampleid;
    id covparm;
    var lowerwaldcl;
RUN;

proc transpose data=cov22cat out=cov22catw3(drop=_NAME_) prefix=ucl_;
    by  n times varid sampleid;
    id covparm;
    var upperwaldcl;
RUN;

data cov22catw4;
    merge cov22catw cov22catw1 cov22catw2 cov22catw3;
    by n times varid sampleid;
RUN;

data icc22cat;
    set cov22catw4;
    pi23 = (constant("pi")**2)/3;
    icc22cat = subject / (subject + time + pi23);

    deriv_subject = (time + pi23) / ((subject + time + pi23)**2);
    deriv_time = -subject / (subject + time + pi23)**2;
    var_delta = (deriv_subject**2 * stderr_subject**2) + (deriv_time**2 * stderr_time**2);
    se_delta = sqrt(var_delta);
    icc22catlower = icc22cat - 1.96*se_delta;
    icc22catupper = icc22cat + 1.96*se_delta;

    icc32cat = subject / (subject + pi23);
    icc32catlower = lcl_subject / (lcl_subject + pi23);
    icc32catupper = ucl_subject / (ucl_subject + pi23);
RUN;


* ICC1 categorical - 3 categories;
proc glimmix data=simdat10 method=laplace ;
    by n times varid sampleid;
    class subject;
    model score13cat = / dist=multinomial;
    random subject;
    covtest / cl;
    ods output CovParms=cov13cat;
RUN;


data icc13cat;
    set cov13cat;
    icc13cat = estimate / (estimate + (constant("pi")**2)/3);
    icc13catlower = lowerwaldcl / (lowerwaldcl + (constant("pi")**2)/3);
    icc13catupper = upperwaldcl / (upperwaldcl + (constant("pi")**2)/3);
RUN;


* ICC 2 and 3 categorical - 3 categories;
proc glimmix data=simdat10 method=laplace ;
    by n times varid sampleid;
    class subject time;
    model score3cat = / dist=multinomial;
    random subject time;
    covtest / cl;
    ods output CovParms=cov23cat;
RUN;

proc transpose data=cov23cat out=cov23catw(drop=_NAME_);
    by  n times varid sampleid;
    id covparm;
    var estimate;
RUN;

proc transpose data=cov23cat out=cov23catw1(drop=_NAME_) prefix=stderr_;
    by  n times varid sampleid;
    id covparm;
    var stderr;
RUN;

proc transpose data=cov23cat out=cov23catw2(drop=_NAME_) prefix=lcl_;
    by  n times varid sampleid;
    id covparm;
    var lowerwaldcl;
RUN;

proc transpose data=cov23cat out=cov23catw3(drop=_NAME_) prefix=ucl_;
    by  n times varid sampleid;
    id covparm;
    var upperwaldcl;
RUN;

data cov23catw4;
    merge cov23catw cov23catw1 cov23catw2 cov23catw3;
    by n times varid sampleid;
RUN;

data icc23cat;
    set cov23catw4;
    pi23 = (constant("pi")**2)/3;
    icc23cat = subject / (subject + time + pi23);

    deriv_subject = (time + pi23) / ((subject + time + pi23)**2);
    deriv_time = -subject / (subject + time + pi23)**2;
    var_delta = (deriv_subject**2 * stderr_subject**2) + (deriv_time**2 * stderr_time**2);
    se_delta = sqrt(var_delta);
    icc23catlower = icc23cat - 1.96*se_delta;
    icc23catupper = icc23cat + 1.96*se_delta;

    icc33cat = subject / (subject + pi23);
    icc33catlower = lcl_subject / (lcl_subject + pi23);
    icc33catupper = ucl_subject / (ucl_subject + pi23);
RUN;


* ICC1 categorical - 5 categories;
proc glimmix data=simdat10 method=laplace ;
    by n times varid sampleid;
    class subject;
    model score15cat = / dist=multinomial;
    random subject;
    covtest / cl;
    ods output CovParms=cov15cat;
RUN;


data icc15cat;
    set cov15cat;
    icc15cat = estimate / (estimate + (constant("pi")**2)/3);
    icc15catlower = lowerwaldcl / (lowerwaldcl + (constant("pi")**2)/3);
    icc15catupper = upperwaldcl / (upperwaldcl + (constant("pi")**2)/3);
RUN;


* ICC 2 and 3 categorical - 5 categories;
proc glimmix data=simdat10 method=laplace ;
    by n times varid sampleid;
    class subject time;
    model score5cat = / dist=multinomial;
    random subject time;
    covtest / cl;
    ods output CovParms=cov25cat;
RUN;

proc transpose data=cov25cat out=cov25catw(drop=_NAME_);
    by  n times varid sampleid;
    id covparm;
    var estimate;
RUN;

proc transpose data=cov25cat out=cov25catw1(drop=_NAME_) prefix=stderr_;
    by  n times varid sampleid;
    id covparm;
    var stderr;
RUN;

proc transpose data=cov25cat out=cov25catw2(drop=_NAME_) prefix=lcl_;
    by  n times varid sampleid;
    id covparm;
    var lowerwaldcl;
RUN;

proc transpose data=cov25cat out=cov25catw3(drop=_NAME_) prefix=ucl_;
    by  n times varid sampleid;
    id covparm;
    var upperwaldcl;
RUN;

data cov25catw4;
    merge cov25catw cov25catw1 cov25catw2 cov25catw3;
    by n times varid sampleid;
RUN;

data icc25cat;
    set cov25catw4;
    pi23 = (constant("pi")**2)/3;
    icc25cat = subject / (subject + time + pi23);

    deriv_subject = (time + pi23) / ((subject + time + pi23)**2);
    deriv_time = -subject / (subject + time + pi23)**2;
    var_delta = (deriv_subject**2 * stderr_subject**2) + (deriv_time**2 * stderr_time**2);
    se_delta = sqrt(var_delta);
    icc25catlower = icc25cat - 1.96*se_delta;
    icc25catupper = icc25cat + 1.96*se_delta;

    icc35cat = subject / (subject + pi23);
    icc35catlower = lcl_subject / (lcl_subject + pi23);
    icc35catupper = ucl_subject / (ucl_subject + pi23);
RUN;


ods listing;

data results;
    merge icc1cont icc2cont
          icc12cat icc22cat
          icc13cat icc23cat
          icc15cat icc25cat;
    by n times varid sampleid;
    drop _NAME_ subject residual time covparm estimate stderr alpha lowerwaldcl upperwaldcl _LABEL_ stderr: lcl: ucl: pi23 deriv: var_delta se_delta;
RUN;

data results2;
    set results;
    * bias;
    ICC1diff_2cat = icc12cat - icc1cont;
    ICC2diff_2cat = icc22cat - icc2cont;
    ICC3diff_2cat = icc32cat - icc3cont;

    ICC1diff_3cat = icc13cat - icc1cont;
    ICC2diff_3cat = icc23cat - icc2cont;
    ICC3diff_3cat = icc33cat - icc3cont;

    ICC1diff_5cat = icc15cat - icc1cont;
    ICC2diff_5cat = icc25cat - icc2cont;
    ICC3diff_5cat = icc35cat - icc3cont;

    * convergence;
    if icc12cat in (0, .) then icc12cat_con = 0; ELSE icc12cat_con = 1;
    if icc22cat in (0, .) then icc22cat_con = 0; ELSE icc22cat_con = 1;
    if icc32cat in (0, .) then icc32cat_con = 0; ELSE icc32cat_con = 1;

    if icc13cat in (0, .) then icc13cat_con = 0; ELSE icc13cat_con = 1;
    if icc23cat in (0, .) then icc23cat_con = 0; ELSE icc23cat_con = 1;
    if icc33cat in (0, .) then icc33cat_con = 0; ELSE icc33cat_con = 1;

    if icc15cat in (0, .) then icc15cat_con = 0; ELSE icc15cat_con = 1;
    if icc25cat in (0, .) then icc25cat_con = 0; ELSE icc25cat_con = 1;
    if icc35cat in (0, .) then icc35cat_con = 0; ELSE icc35cat_con = 1;

    * singular;
    if icc12cat_con = 0 then icc12cat_sin = .; else if icc12catlower eq . then icc12cat_sin = 1; ELSE icc12cat_sin = 0;
    if icc22cat_con = 0 then icc22cat_sin = .; else if icc22catlower eq . then icc22cat_sin = 1; ELSE icc22cat_sin = 0;
    if icc32cat_con = 0 then icc32cat_sin = .; else if icc32catlower eq . then icc32cat_sin = 1; ELSE icc32cat_sin = 0;

    if icc13cat_con = 0 then icc13cat_sin = .; else if icc13catlower eq . then icc13cat_sin = 1; ELSE icc13cat_sin = 0;
    if icc23cat_con = 0 then icc23cat_sin = .; else if icc23catlower eq . then icc23cat_sin = 1; ELSE icc23cat_sin = 0;
    if icc33cat_con = 0 then icc33cat_sin = .; else if icc33catlower eq . then icc33cat_sin = 1; ELSE icc33cat_sin = 0;

    if icc15cat_con = 0 then icc15cat_sin = .; else if icc15catlower eq . then icc15cat_sin = 1; ELSE icc15cat_sin = 0;
    if icc25cat_con = 0 then icc25cat_sin = .; else if icc25catlower eq . then icc25cat_sin = 1; ELSE icc25cat_sin = 0;
    if icc35cat_con = 0 then icc35cat_sin = .; else if icc35catlower eq . then icc35cat_sin = 1; ELSE icc35cat_sin = 0;


    * true values;
    true_ICC1 = varid / (varid + 1);
    true_ICC2 = varid / (varid + 2 + 1);
    true_ICC3 = varid / (varid + 1);

    * coverage;
    IF ICC12catlower <= true_ICC1 <= ICC12catupper then ICC1cover_2cat = 1; ELSE ICC1cover_2cat = 0;
    IF ICC22catlower <= true_ICC2 <= ICC22catupper then ICC2cover_2cat = 1; ELSE ICC2cover_2cat = 0;
    IF ICC32catlower <= true_ICC3 <= ICC32catupper then ICC3cover_2cat = 1; ELSE ICC3cover_2cat = 0;

    IF ICC13catlower <= true_ICC1 <= ICC13catupper then ICC1cover_3cat = 1; ELSE ICC1cover_3cat = 0;
    IF ICC23catlower <= true_ICC2 <= ICC23catupper then ICC2cover_3cat = 1; ELSE ICC2cover_3cat = 0;
    IF ICC33catlower <= true_ICC3 <= ICC33catupper then ICC3cover_3cat = 1; ELSE ICC3cover_3cat = 0;

    IF ICC15catlower <= true_ICC1 <= ICC15catupper then ICC1cover_5cat = 1; ELSE ICC1cover_5cat = 0;
    IF ICC25catlower <= true_ICC2 <= ICC25catupper then ICC2cover_5cat = 1; ELSE ICC2cover_5cat = 0;
    IF ICC35catlower <= true_ICC3 <= ICC35catupper then ICC3cover_5cat = 1; ELSE ICC3cover_5cat = 0;

    * Fisher z CIs;
    icc12cat_z = 0.5 * LOG( (1+(times-1)*icc12cat) / (1 - icc12cat) );
    icc12cat_zvar = times / (2*(N-2)*(times-1));
    icc12cat_zlower = icc12cat - 1.96*sqrt(icc12cat_zvar);
    icc12cat_zupper = icc12cat + 1.96*sqrt(icc12cat_zvar);
    icc12catlower_f = (exp(2*icc12cat_zlower)-1) / (exp(2*icc12cat_zlower)+times-1);
    icc12catupper_f = (exp(2*icc12cat_zupper)-1) / (exp(2*icc12cat_zupper)+times-1);
    IF icc12catlower_f <= true_ICC1 <= icc12catupper_f then ICC1cover_2cat_f = 1; ELSE ICC1cover_2cat_f = 0;

    icc22cat_z = 0.5 * LOG( (1+(times-1)*icc22cat) / (1 - icc22cat) );
    icc22cat_zvar = times / (2*(N-2)*(times-1));
    icc22cat_zlower = icc22cat - 1.96*sqrt(icc22cat_zvar);
    icc22cat_zupper = icc22cat + 1.96*sqrt(icc22cat_zvar);
    icc22catlower_f = (exp(2*icc22cat_zlower)-1) / (exp(2*icc22cat_zlower)+times-1);
    icc22catupper_f = (exp(2*icc22cat_zupper)-1) / (exp(2*icc22cat_zupper)+times-1);
    IF icc22catlower_f <= true_ICC1 <= icc22catupper_f then ICC2cover_2cat_f = 1; ELSE ICC2cover_2cat_f = 0;

    icc32cat_z = 0.5 * LOG( (1+(times-1)*icc32cat) / (1 - icc32cat) );
    icc32cat_zvar = times / (2*(N-2)*(times-1));
    icc32cat_zlower = icc32cat - 1.96*sqrt(icc32cat_zvar);
    icc32cat_zupper = icc32cat + 1.96*sqrt(icc32cat_zvar);
    icc32catlower_f = (exp(2*icc32cat_zlower)-1) / (exp(2*icc32cat_zlower)+times-1);
    icc32catupper_f = (exp(2*icc32cat_zupper)-1) / (exp(2*icc32cat_zupper)+times-1);
    IF icc32catlower_f <= true_ICC1 <= icc32catupper_f then ICC3cover_2cat_f = 1; ELSE ICC3cover_2cat_f = 0;

    icc13cat_z = 0.5 * LOG( (1+(times-1)*icc13cat) / (1 - icc13cat) );
    icc13cat_zvar = times / (2*(N-2)*(times-1));
    icc13cat_zlower = icc13cat - 1.96*sqrt(icc13cat_zvar);
    icc13cat_zupper = icc13cat + 1.96*sqrt(icc13cat_zvar);
    icc13catlower_f = (exp(2*icc13cat_zlower)-1) / (exp(2*icc13cat_zlower)+times-1);
    icc13catupper_f = (exp(2*icc13cat_zupper)-1) / (exp(2*icc13cat_zupper)+times-1);
    IF icc13catlower_f <= true_ICC1 <= icc13catupper_f then ICC1cover_3cat_f = 1; ELSE ICC1cover_3cat_f = 0;

    icc23cat_z = 0.5 * LOG( (1+(times-1)*icc23cat) / (1 - icc23cat) );
    icc23cat_zvar = times / (2*(N-2)*(times-1));
    icc23cat_zlower = icc23cat - 1.96*sqrt(icc23cat_zvar);
    icc23cat_zupper = icc23cat + 1.96*sqrt(icc23cat_zvar);
    icc23catlower_f = (exp(2*icc23cat_zlower)-1) / (exp(2*icc23cat_zlower)+times-1);
    icc23catupper_f = (exp(2*icc23cat_zupper)-1) / (exp(2*icc23cat_zupper)+times-1);
    IF icc23catlower_f <= true_ICC1 <= icc23catupper_f then ICC2cover_3cat_f = 1; ELSE ICC2cover_3cat_f = 0;

    icc33cat_z = 0.5 * LOG( (1+(times-1)*icc33cat) / (1 - icc33cat) );
    icc33cat_zvar = times / (2*(N-2)*(times-1));
    icc33cat_zlower = icc33cat - 1.96*sqrt(icc33cat_zvar);
    icc33cat_zupper = icc33cat + 1.96*sqrt(icc33cat_zvar);
    icc33catlower_f = (exp(2*icc33cat_zlower)-1) / (exp(2*icc33cat_zlower)+times-1);
    icc33catupper_f = (exp(2*icc33cat_zupper)-1) / (exp(2*icc33cat_zupper)+times-1);
    IF icc33catlower_f <= true_ICC1 <= icc33catupper_f then ICC3cover_3cat_f = 1; ELSE ICC3cover_3cat_f = 0;

    icc15cat_z = 0.5 * LOG( (1+(times-1)*icc15cat) / (1 - icc15cat) );
    icc15cat_zvar = times / (2*(N-2)*(times-1));
    icc15cat_zlower = icc15cat - 1.96*sqrt(icc15cat_zvar);
    icc15cat_zupper = icc15cat + 1.96*sqrt(icc15cat_zvar);
    icc15catlower_f = (exp(2*icc15cat_zlower)-1) / (exp(2*icc15cat_zlower)+times-1);
    icc15catupper_f = (exp(2*icc15cat_zupper)-1) / (exp(2*icc15cat_zupper)+times-1);
    IF icc15catlower_f <= true_ICC1 <= icc15catupper_f then ICC1cover_5cat_f = 1; ELSE ICC1cover_5cat_f = 0;

    icc25cat_z = 0.5 * LOG( (1+(times-1)*icc25cat) / (1 - icc25cat) );
    icc25cat_zvar = times / (2*(N-2)*(times-1));
    icc25cat_zlower = icc25cat - 1.96*sqrt(icc25cat_zvar);
    icc25cat_zupper = icc25cat + 1.96*sqrt(icc25cat_zvar);
    icc25catlower_f = (exp(2*icc25cat_zlower)-1) / (exp(2*icc25cat_zlower)+times-1);
    icc25catupper_f = (exp(2*icc25cat_zupper)-1) / (exp(2*icc25cat_zupper)+times-1);
    IF icc25catlower_f <= true_ICC1 <= icc25catupper_f then ICC2cover_5cat_f = 1; ELSE ICC2cover_5cat_f = 0;

    icc35cat_z = 0.5 * LOG( (1+(times-1)*icc35cat) / (1 - icc35cat) );
    icc35cat_zvar = times / (2*(N-2)*(times-1));
    icc35cat_zlower = icc35cat - 1.96*sqrt(icc35cat_zvar);
    icc35cat_zupper = icc35cat + 1.96*sqrt(icc35cat_zvar);
    icc35catlower_f = (exp(2*icc35cat_zlower)-1) / (exp(2*icc35cat_zlower)+times-1);
    icc35catupper_f = (exp(2*icc35cat_zupper)-1) / (exp(2*icc35cat_zupper)+times-1);
    IF icc35catlower_f <= true_ICC1 <= icc35catupper_f then ICC3cover_5cat_f = 1; ELSE ICC3cover_5cat_f = 0;

RUN;

ods trace on;
*< Summarise convergence and singular fit;
proc freq data =results2;
    by n times varid;
    tables icc12cat_con icc22cat_con icc32cat_con
           icc13cat_con icc23cat_con icc33cat_con
           icc15cat_con icc25cat_con icc35cat_con
           icc12cat_sin icc22cat_sin icc32cat_sin
           icc13cat_sin icc23cat_sin icc33cat_sin
           icc15cat_sin icc25cat_sin icc35cat_sin;
    ods output OneWayFreqs = results_convergence;
RUN;

data results_convergence2(where=(status=1));
    set results_convergence;
    status = SUM(
           icc12cat_con, icc22cat_con, icc32cat_con,
           icc13cat_con, icc23cat_con, icc33cat_con,
           icc15cat_con, icc25cat_con, icc35cat_con,
           icc12cat_sin, icc22cat_sin, icc32cat_sin,
           icc13cat_sin, icc23cat_sin, icc33cat_sin,
           icc15cat_sin, icc25cat_sin, icc35cat_sin);
    keep n times varid table status frequency percent;
RUN;


*< Summarise bias;

* subset of estimates not based on singular fit - do it by setting bias and coverage to NA;
data results3;
    set results2;
    if (icc12cat_con = 0 OR icc12cat_sin = 1) then do; ICC1diff_2cat = .; ICC1cover_2cat = .; ICC1cover_2cat_f = .; end;
    if (icc22cat_con = 0 OR icc22cat_sin = 1) then do; ICC2diff_2cat = .; ICC2cover_2cat = .; ICC2cover_2cat_f = .; end;
    if (icc32cat_con = 0 OR icc32cat_sin = 1) then do; ICC3diff_2cat = .; ICC3cover_2cat = .; ICC3cover_2cat_f = .; end;

    if (icc13cat_con = 0 OR icc13cat_sin = 1) then do; ICC1diff_3cat = .; ICC1cover_3cat = .; ICC1cover_3cat_f = .; end;
    if (icc23cat_con = 0 OR icc23cat_sin = 1) then do; ICC2diff_3cat = .; ICC2cover_3cat = .; ICC2cover_3cat_f = .; end;
    if (icc33cat_con = 0 OR icc33cat_sin = 1) then do; ICC3diff_3cat = .; ICC3cover_3cat = .; ICC3cover_3cat_f = .; end;

    if (icc15cat_con = 0 OR icc15cat_sin = 1) then do; ICC1diff_5cat = .; ICC1cover_5cat = .; ICC1cover_5cat_f = .; end;
    if (icc25cat_con = 0 OR icc25cat_sin = 1) then do; ICC2diff_5cat = .; ICC2cover_5cat = .; ICC2cover_5cat_f = .; end;
    if (icc35cat_con = 0 OR icc35cat_sin = 1) then do; ICC3diff_5cat = .; ICC3cover_5cat = .; ICC3cover_5cat_f = .; end;
RUN;


proc means data=results3 mean;
    class n times varid;
    var ICC1diff_2cat ICC2diff_2cat ICC3diff_2cat
        ICC1diff_3cat ICC2diff_3cat ICC3diff_3cat
        ICC1diff_5cat ICC2diff_5cat ICC3diff_5cat;
    ods output Summary=results_bias(drop=Vname:);
RUN;

proc means data=results3 n mean var;
    class n times varid;
    var ICC1diff_2cat ICC2diff_2cat ICC3diff_2cat
        ICC1diff_3cat ICC2diff_3cat ICC3diff_3cat
        ICC1diff_5cat ICC2diff_5cat ICC3diff_5cat;
    ods output Summary=results_bias_details(drop=Vname:);
RUN;

*< Summarise coverage;
proc means data=results3 mean;
    class n times varid;
    var ICC1cover_2cat ICC2cover_2cat ICC3cover_2cat
        ICC1cover_3cat ICC2cover_3cat ICC3cover_3cat
        ICC1cover_5cat ICC2cover_5cat ICC3cover_5cat;
    ods output Summary=results_coverage(drop=Vname:);
RUN;

proc means data=results3 mean;
    class n times varid;
    var ICC1cover_2cat_f ICC2cover_2cat_f ICC3cover_2cat_f
        ICC1cover_3cat_f ICC2cover_3cat_f ICC3cover_3cat_f
        ICC1cover_5cat_f ICC2cover_5cat_f ICC3cover_5cat_f;
    ods output Summary=results_coverage_f(drop=Vname:);
RUN;

\end{lstlisting}

\end{document}